\documentclass[aps,prd,reprint,superscriptaddress,nofootinbib,floatfix]{revtex4-2}

\usepackage[T1]{fontenc}
\usepackage{lmodern}
\usepackage{microtype}
\usepackage{amsmath,amssymb,amsthm,mathtools,bm}
\usepackage{booktabs}
\usepackage{array}
\usepackage{graphicx}
\usepackage{xcolor}
\usepackage{enumitem}
\usepackage{hyperref}

\graphicspath{{figures/}}
\hypersetup{
  colorlinks=true,
  linkcolor=blue!45!black,
  citecolor=green!35!black,
  urlcolor=blue!55!black,
  pdftitle={Gauge-Invariant Matter on a Dynamical Graph},
  pdfauthor={Maxim V. Churilov}
}
\setlist{nosep,leftmargin=*}
\newtheorem{theorem}{Theorem}
\newtheorem{proposition}[theorem]{Proposition}
\newtheorem{corollary}[theorem]{Corollary}
\newtheorem{lemma}[theorem]{Lemma}
\theoremstyle{definition}
\newtheorem{definition}[theorem]{Definition}
\newtheorem{assumption}[theorem]{Assumption}
\theoremstyle{remark}
\newtheorem{remark}[theorem]{Remark}

\newcommand{\Hh}{\mathcal H}
\newcommand{\Ecal}{\mathcal E}
\newcommand{\Tr}{\operatorname{Tr}}
\newcommand{\tr}{\operatorname{tr}}
\newcommand{\rank}{\operatorname{rank}}
\newcommand{\spec}{\operatorname{spec}}
\newcommand{\dd}{\mathrm d}
\newcommand{\sgn}{\operatorname{sgn}}

\newcommand{\ov}{\mathrm{ov}}
\newcommand{\phys}{\mathrm{phys}}
\newcommand{\amb}{\mathrm{amb}}

\makeatletter
\AtBeginDocument{%
  \@ifpackageloaded{hyperref}{\hypersetup{hidelinks}}{}%
}
\makeatother

\begin{document}

\title{Gauge-Invariant Matter on a Dynamical Graph}

\author{Maxim V. Churilov}
\email{churilovm1305@gmail.com}
\affiliation{Independent Researcher, Orenburg, Russia}
\date{November 29, 2026}

\begin{abstract}
What can a local move do when it must create a gauge link and transport a charge at the same time? We study a finite ambient graph with an inactive singlet and an active $L^2(K)$ sector on each potential edge, for a compact group $K$. For a charge of type $r$, we classify the single-link transport intertwiners: on a newly activated link their wavefunctions are $U\mapsto r(U)C$, with $C$ commuting with $r(K)$. An irreducible charge thus has one isometric creation-and-transport channel up to phase. With a conjugate spectator this move gives an exact two-state evolution inside the Gauss-law subspace. A commutator of local occupation observables has norm at least $2|\sin(2\Gamma t)|$, independent of the initial active-path length. A uniform locality bound based only on that distance is therefore impossible, even on physical states, whereas a Lieb--Robinson bound holds in the fixed ambient metric for uniformly bounded local interactions. We also give determinant estimates for fixed graph configurations and index-stability criteria conditional on a gapped Wilson kernel. A finite block-kernel construction gives a uniform gap for arbitrary active configurations and an explicit edge-change certificate, without deriving a gap for the dynamical graph Hamiltonian or a continuum limit.

\end{abstract}

\maketitle

\section{Introduction}
\label{sec:intro}

Hamiltonian lattice gauge theory normally assumes that the underlying lattice is fixed.  In graphity and related graph-changing models, by contrast, adjacency belongs to the quantum state itself \cite{hamma2010,konopka2008}.  This creates a basic kinematic tension: Gauss' law must be exact before any low-energy geometry has been selected, whereas locality, orientation, spin structure, and a continuum metric can only be properties of a phase.

Gauge theory on fixed graphs is well developed, from Wilson and Kogut--Susskind formulations to quantum-link truncations and Hamiltonian simulation \cite{wilson1974,kogut1975,chandrasekharan1997,banerjee2012,davoudi2021}.  Recent work has treated finite-group gauge fields and overlap-type fermions on general graphs \cite{majid2025,matsuura2025}; graph-changing gauge-invariant dynamics also appears in the distinct spin-network setting \cite{guedes2025}.  The purpose of this paper is narrower than a construction of quantum gravity or of an interacting chiral gauge measure.  We ask which exact operator statements survive when links can be created, removed, or recoupled, and we prove exactly which invariance, locality, and spectral-stability properties a specific, globally defined class of graph moves possesses, separating unconditional statements from explicitly conditional ones.

The model differs from the one in the author's companion manuscript, \emph{Virtual-Edge Locality in Quantum-Dynamical Graphs}. There an occupation qubit is tensored with a full gauge register, which exists even on an inactive link, and a virtual activation can mediate a low-energy interaction after the link is eliminated. Here the inactive sector is one dimensional. We ask which intertwiners can activate an edge while moving a charge, and how far a gauge-invariant observable can propagate during the exact microscopic dynamics. We do not use virtual-edge elimination, Kac scaling, or a cluster expansion.

Sections~\ref{sec:kinematics}--\ref{sec:locality} introduce the endpoint gauge action, classify the transport channels, and prove the physical-sector counterexample. The compact-group conditional expectation and bounded perturbation arguments are standard; they fix the algebra and domain on which the statements hold. Sections~\ref{sec:forces}--\ref{sec:stability} give two distinct applications on configurations: determinant-induced graph energies and conditional stability of a specified Wilson kernel. The large regular-graph ensembles in the entropy estimate are not the subgraphs of a fixed bounded-degree ambient family. Section~\ref{sec:continuum} records rather than resolves the obstacles to a continuum limit.

\begin{figure*}[!t]
\centering
\includegraphics[width=0.92\textwidth]{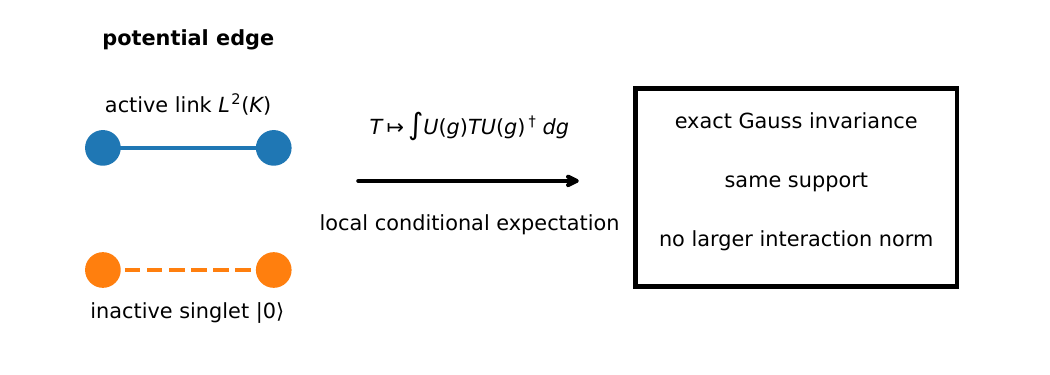}
\caption{A potential edge has an inactive singlet sector and an active $L^2(K)$ link sector.  Haar averaging projects a local seed move onto the gauge commutant.  The projection is exact, support preserving, and norm contractive, so it can be inserted into a graph-changing Hamiltonian without enlarging the ambient Lieb--Robinson interaction norm.}
\label{fig:architecture}
\end{figure*}

Figure~\ref{fig:architecture} summarizes the microscopic logic.  Gauge symmetry is imposed by a local projection before any continuum claim.

\section{Ambient complex and edge kinematics}
\label{sec:kinematics}

\subsection{Standing assumptions}

All constructions in this paper are anchored to fixed, state-independent ambient data.

\begin{assumption}[Ambient data]
\label{ass:ambient}
Throughout, we fix:
\begin{enumerate}[label=(A\arabic*)]
\item a compact gauge group $K$ with normalized Haar measure; where Laplace--Casimir operators appear, $K$ is a compact Lie group (for finite $K$ one may choose any bounded self-adjoint electric operator commuting with both regular actions and every statement simplifies);
\item a finite vertex set $V$, $|V|=N$, a potential-edge set $E_{\rm pot}\subseteq\binom V2$ of maximal degree $q$, and a finite catalog $\mathcal P_{\rm pot}$ of closed walks in $(V,E_{\rm pot})$ of length at most $\ell_{\max}$ (\emph{potential plaquettes}).  The \emph{ambient metric} $d_\amb$ is the graph metric of $(V,E_{\rm pot})$;
\item a finite-dimensional matter space at each vertex (local spin or occupation degrees of freedom, including finitely many fermionic modes).  If $r$ denotes the internal one-particle representation used on links, the local many-body implementer $\mathcal R_i(g)$ is fixed by the operator convention
\begin{equation*}
 \mathcal R_i(g)\,\psi_i\,\mathcal R_i(g)^\dagger=r(g)^{-1}\psi_i .
\end{equation*}
(On fermionic Fock space, $\mathcal R_i(g)$ may be chosen as the corresponding second-quantized implementer.)
\item for fermions we use the graded tensor product of local CAR algebras. The Hamiltonian interactions and graph-move seeds are parity even. The ordinary-commutator locality bounds below are for parity-even local observables; no such commutator bound for two disjoint odd fields is asserted. In an ordinary spin tensor product the parity restriction is unnecessary.
\item a finite catalog $\{T_s\}$ of bounded seed moves, $\|T_s\|\le1$, each supported on a vertex--edge region $Z_s$ of ambient diameter at most $R$.
\end{enumerate}
The \emph{set of possible edges} is fixed and their activation is dynamical; the ambient complex is not.  Statements uniform in $N$ refer only to families with common bounds on $q,R,\ell_{\max}$, the number of catalog terms meeting each site, and the local interaction norms.
\end{assumption}

This choice eliminates at the level of definitions the ambiguity of ``state-dependent cycle sets'' and ``graphs that do not yet exist'': every operator below is defined once and for all on the fixed Hilbert space of the ambient complex.

\subsection{Potential-edge Hilbert space and gauge action}

Orient each potential edge $e=(i,j)$ for bookkeeping and define
\begin{equation}
 \Hh_e=\mathbb C|0\rangle_e\oplus
 \left(|1\rangle_e\otimes L^2(K,\dd U)\right).
 \label{eq:edge-space}
\end{equation}
The inactive state $|0\rangle_e$ is a gauge singlet.  Every active-sector multiplication or differential operator used below is extended by zero on $\mathbb C|0\rangle_e$; thus $r(U_e)$, $\bm E_e^2$, and products of link multipliers are globally defined on $\Hh_e$.  On the active sector, the left and right regular representations are
\begin{equation}
 [L_e(g)f](U)=f(g^{-1}U),\qquad [R_e(g)f](U)=f(Ug).
 \label{eq:regular}
\end{equation}
For a gauge parameter $\bm g=(g_1,\ldots,g_N)$, the full action is
\begin{equation}
 \mathcal U(\bm g)=\prod_i \mathcal R_i(g_i)
 \prod_{e=(i,j)\in E_{\rm pot}}\left[|0\rangle\langle0|_e\oplus
 L_e(g_i)R_e(g_j)\right].
 \label{eq:gauge-action}
\end{equation}
The total Hilbert space is $\Hh=\bigotimes_i\Hh_i\otimes\bigotimes_{e\in E_{\rm pot}}\Hh_e$, a fixed tensor product over the ambient complex (graded for local fermion operators).

The following elementary lemma pins the conventions at the operator level; we state it because sign and inverse conventions are a standard source of silent errors in graph-changing constructions.

\begin{lemma}[Covariance conventions]
\label{lem:convention}
Let $M_{ab}$ denote multiplication by the matrix element $U\mapsto U_{ab}$ in a fixed unitary representation $r$ of $K$ on the active sector of edge $e=(i,j)$.  Then for all $g_i,g_j\in K$,
\begin{align}
 &\bigl[L_e(g_i)R_e(g_j)\bigr]M_{ab}
 \bigl[L_e(g_i)R_e(g_j)\bigr]^{\dagger}\nonumber\\
 &\qquad=\sum_{c,d}r(g_i^{-1})_{ac}\,M_{cd}\,r(g_j)_{db}.
 \label{eq:convention}
\end{align}
That is, the link coordinate transforms as $U_{ij}\mapsto g_i^{-1}U_{ij}g_j$.  Consequently the covariant hopping bilinear $\psi_i^\dagger r(U_e)\psi_j$ is invariant under Eq.~\eqref{eq:gauge-action} with the matter convention in Assumption~\ref{ass:ambient}, and $\operatorname{Re}\tr_r U_p$ is invariant for every closed walk $p$.
\end{lemma}

\begin{proof}
For $f\in L^2(K)$,
Equation~\eqref{eq:regular} gives $[L(g_i)R(g_j)f](U)=f(g_i^{-1}Ug_j)$ and $[L(g_i)R(g_j)]^\dagger=L(g_i^{-1})R(g_j^{-1})$.  Writing $V=L_e(g_i)R_e(g_j)$ and composing the three maps yields
$[VM_{ab}V^\dagger f](U)=(g_i^{-1}Ug_j)_{ab}f(U)$.  Expanding this matrix element gives Eq.~\eqref{eq:convention}.  Under Assumption~\ref{ass:ambient}, $\psi_i\mapsto r(g_i)^{-1}\psi_i$ and $\psi_i^\dagger\mapsto\psi_i^\dagger r(g_i)$, so the endpoint factors cancel in $\psi_i^\dagger r(U_e)\psi_j$; they cancel telescopically around a closed walk.  Finally, $g\mapsto L(g)$ and $g\mapsto R(g)$ are genuine representations, so Eq.~\eqref{eq:gauge-action} is a representation of $K^V$, not an antirepresentation.
\end{proof}

For any oriented ambient walk $p=(v_0,v_1,\ldots,v_\ell)$, define its ordered link multiplier by
\begin{equation}
 U_p=U_{v_0v_1}^{(\sigma_1)}U_{v_1v_2}^{(\sigma_2)}\cdots
 U_{v_{\ell-1}v_\ell}^{(\sigma_\ell)},
 \label{eq:oriented-holonomy}
\end{equation}
where $U_{ab}^{(\sigma)}=U_e$ if the traversal agrees with the bookkeeping orientation of $e=\{a,b\}$ and $U_{ab}^{(\sigma)}=U_e^{-1}$ otherwise.  Thus path hopping and plaquette holonomies are globally defined and orientation consistent.

Define the normalized constant Haar state by its $L^2$ wavefunction,
\begin{equation}
 |\Omega\rangle_e=|1\rangle_e\otimes\mathbf 1_K,
 \qquad \mathbf 1_K(U)=1,
 \label{eq:Haar-state}
\end{equation}
where $\|\mathbf 1_K\|_{L^2(K)}=1$ for normalized Haar measure; no distributional shorthand such as $\int|U\rangle\,\dd U$ is needed.

\begin{proposition}[Unique neutral rank-one creation]
\label{prop:Haar-unique}
The subspace of $L^2(K)$ invariant under independent left and right regular translations is one dimensional and is spanned by the constant Haar wavefunction.  Consequently, up to phase,
\begin{equation}
 b_e^\dagger=|\Omega\rangle_e\langle0|
 \label{eq:Haar-creation}
\end{equation}
is the unique norm-one rank-one intertwiner from the inactive singlet to the active link, up to the phase displayed above. This concerns invariant vectors and intertwiners, not invariant rays: a nontrivial one-dimensional character can have an invariant density matrix without furnishing a neutral creation channel.
\end{proposition}

\begin{proof}
The weak integral $P=\int_K L(g)\,\dd g$ is idempotent and self-adjoint by translation invariance of Haar measure, hence the orthogonal projection onto the left-invariant subspace, and $(Pf)(U)=\int_K f(g^{-1}U)\,\dd g=\int_K f\,\dd U'$ is constant almost everywhere.  Every left-invariant $f$ satisfies $f=Pf$, so $f$ is almost everywhere constant.  The normalized constant is also right invariant.  Any rank-one intertwiner from the trivial inactive representation must land in this bi-invariant subspace.
\end{proof}

Charged edge creation is not excluded: it requires simultaneous endpoint matter or intertwiner data whose total representation contains a singlet.  Proposition~\ref{prop:Haar-unique} classifies the genuinely neutral one-edge channel.

\section{Haar averaging as a normal conditional expectation}
\label{sec:projection}

For a bounded seed operator $T$ supported on a finite vertex--edge region $Z$, let $V_Z$ contain every vertex factor in $Z$ and every endpoint of an edge factor in $Z$, let $G_Z=K^{V_Z}$ with Haar measure $\dd\bm g$ and define
\begin{equation}
 \Ecal_Z(T)=\int_{G_Z}\dd\bm g\,
 \mathcal U_Z(\bm g)\,T\,\mathcal U_Z(\bm g)^\dagger .
 \label{eq:gauge-average}
\end{equation}
Because the local Hilbert space contains $L^2(K)$ factors, it is infinite dimensional whenever $K$ is; the statements below are therefore formulated on trace ideals and on the full bounded algebra, not on a finite matrix algebra.

\begin{theorem}[Normal conditional expectation and optimal projection]
\label{thm:conditional-expectation}
Let $\Hh_Z$ be a separable Hilbert space carrying a strongly continuous unitary representation $\bm g\mapsto\mathcal U_Z(\bm g)$ of the compact group $G_Z$.  Then Eq.~\eqref{eq:gauge-average}, read weakly, defines a map $\Ecal_Z:B(\Hh_Z)\to B(\Hh_Z)$ with the following properties.
\begin{enumerate}[label=(\roman*)]
\item $\Ecal_Z$ is unital, completely positive, idempotent, and normal (weak-$*$ continuous); its range is the fixed-point von Neumann algebra, namely the commutant $\{\mathcal U_Z(G_Z)\}'$.  It is a conditional expectation in the sense of Umegaki \cite{umegaki1954}.
\item For every $1\le p<\infty$, $\Ecal_Z$ maps the Schatten ideal $S_p$ into itself, the integral converging as a Bochner integral in $S_p$, and
\begin{equation}
 \|\Ecal_Z(T)\|_p\le\|T\|_p,\qquad T\in S_p;
 \label{eq:Schatten-contraction}
\end{equation}
the same contraction holds in operator norm.  On $S_1$ the trace is preserved: $\Tr\Ecal_Z(T)=\Tr T$.  (No trace-preservation statement is made on $B(\Hh_Z)$, where the ordinary trace is not finite on all bounded operators in infinite dimension.)
\item On $S_2$, $\Ecal_Z$ is the orthogonal projection onto $S_2\cap\{\mathcal U_Z(G_Z)\}'$ and therefore uniquely minimizes $\|T-X\|_2$ over gauge-invariant Hilbert--Schmidt $X$.
\item If $\sup_{\bm g}\|\mathcal U_Z(\bm g)T\mathcal U_Z(\bm g)^\dagger-T\|\le\varepsilon$, then $\|T-\Ecal_Z(T)\|\le\varepsilon$.
\end{enumerate}
\end{theorem}

\begin{proof}
For unit vectors $\varphi,\psi$ the map $\bm g\mapsto\langle\varphi,\mathcal U(\bm g)T\,\mathcal U(\bm g)^\dagger\psi\rangle$ is continuous and bounded by $\|T\|$, so the Haar integral defines a bounded sesquilinear form and hence $\Ecal_Z(T)\in B(\Hh_Z)$ with $\|\Ecal_Z(T)\|\le\|T\|$.  Complete positivity follows because positivity of matrices over $B(\Hh_Z)$ is preserved by each unitary conjugation and by weak limits of averages; unitality is immediate.  Translation invariance of Haar measure gives $\mathcal U(\bm h)\Ecal_Z(T)\mathcal U(\bm h)^\dagger=\Ecal_Z(T)$ and idempotence; conversely every fixed point commutes with all $\mathcal U(\bm g)$, identifying the range with the commutant, which is a von Neumann algebra.  For $T\in S_p$ with $p<\infty$, approximate $T$ in $S_p$ by finite-rank operators; strong continuity of $\bm g\mapsto\mathcal U(\bm g)$ then makes $\bm g\mapsto\mathcal U(\bm g)T\mathcal U(\bm g)^\dagger$ continuous in $S_p$ norm (unitary conjugation is an $S_p$ isometry \cite{simon2005}), so the integral converges as a Bochner integral in $S_p$, and Eq.~\eqref{eq:Schatten-contraction} follows from convexity of the $S_p$ norm.  The trace is a continuous linear functional on $S_1$ invariant under each conjugation, giving trace preservation there.  Restricted to $S_1$, $\Ecal_Z$ is a contraction whose Banach adjoint on $B(\Hh_Z)=S_1^*$ is again $\Ecal_Z$; hence $\Ecal_Z$ is weak-$*$ continuous, i.e.\ normal.  On $S_2$, Haar invariance gives $\langle\Ecal_Z(S),T\rangle_{\rm HS}=\langle S,\Ecal_Z(T)\rangle_{\rm HS}$, so $\Ecal_Z$ is a self-adjoint idempotent contraction, i.e.\ the orthogonal projection onto its range.  Finally, $T-\Ecal_Z(T)$ is the weak integral of $T-\mathcal U(\bm g)T\mathcal U(\bm g)^\dagger$, whose norm is at most $\varepsilon$ pointwise.
\end{proof}

The representation-theoretic content is explicit.  If
\begin{equation}
 \Hh_Z=\bigoplus_{\lambda\in\widehat{G_Z}}V_\lambda\otimes M_\lambda
 \label{eq:isotypic}
\end{equation}
is the isotypic decomposition (a strongly convergent orthogonal sum; the multiplicity spaces $M_\lambda$ may be infinite dimensional), then Schur orthogonality gives, first for finite-rank $T$, then in $S_p$ norm on each Schatten ideal, and ultraweakly on $B(\Hh_Z)$,
\begin{equation}
 \Ecal_Z(T)=\bigoplus_\lambda
 \frac{I_{V_\lambda}}{\dim V_\lambda}\otimes
 \Tr_{V_\lambda}(P_\lambda T P_\lambda).
 \label{eq:block-formula}
\end{equation}
All blocks between inequivalent local-charge sectors vanish; within a fixed sector, the move acts only on multiplicity and intertwiner data.

\begin{proposition}[Support and interaction-norm preservation]
\label{prop:support}
If the gauge action is a tensor product of on-site and incident-link actions and $T$ is supported on $Z$, then $\Ecal_Z(T)$ is supported on the same region.  For an interaction $\Phi$, any positive weighted norm of the form
\begin{equation}
 \|\Phi\|_w=\sup_x\sum_{Z\ni x}w(Z)\|\Phi(Z)\|
 \label{eq:interaction-norm}
\end{equation}
is nonincreasing under termwise gauge projection.  The same holds for the two-point $F$-norms used in Lieb--Robinson theory.
\end{proposition}

\begin{proof}
Conjugating an identity tensor factor leaves it equal to the identity, so no external degree of freedom enters the support.  The norm estimate follows term by term from Theorem~\ref{thm:conditional-expectation} and positivity of the weights.
\end{proof}

Exactness of the projection would be vacuous if it annihilated every interesting move.  It does not: the elementary moves are already elements of the commutant, and the projection of a charged seed is computed by the selection rule.

\begin{lemma}[Move catalog and nonvanishing]
\label{lem:catalog}
Let $e=(i,j)$ and $f=(j,k)$ be potential edges.  Then:
\begin{enumerate}[label=(\alph*)]
\item the neutral creation, deletion, and rewiring operators
\begin{equation}
 b_e^\dagger=|\Omega\rangle_e\langle0|,\qquad
 b_e=|0\rangle_e\langle\Omega|,\qquad
 W_{e\to f}=b_f^\dagger\otimes b_e
 \label{eq:moves}
\end{equation}
commute with every gauge unitary in Eq.~\eqref{eq:gauge-action}; in particular $\Ecal_Z$ fixes them, and each has operator norm one, so none of them vanishes;
\item a charged hop along an \emph{active} path $p$ from $i$ to $j$, $T=\psi_i^\dagger\,r(U_p)\,\psi_j$, is likewise fixed by $\Ecal_Z$ and is nonzero when the site creation/annihilation matrix elements are nonzero on an allowed endpoint sector (as in the vacuum-plus-one-particle sector below);
\item a bare charged seed on an inactive channel, e.g.\ $\psi_i^\dagger\psi_j$ between sites carrying nontrivial $r_i\otimes\bar r_j$ with no invariant vector, satisfies $\Ecal_Z(T)=0$: the selection rule Eq.~\eqref{eq:block-formula} forbids it.  More generally $\Ecal_Z(T)\neq0$ if and only if $T$ has a nonzero component in the gauge commutant, and this component is computable blockwise from Eq.~\eqref{eq:block-formula}.
\end{enumerate}
\end{lemma}

\begin{proof}
(a) The inactive projector and $|\Omega\rangle_e$ are invariant (Proposition~\ref{prop:Haar-unique}), so each operator in Eq.~\eqref{eq:moves} intertwines trivial representations; norms are evident.  (b) Lemma~\ref{lem:convention} and cancellation along the path.  (c) A rank-one operator between inequivalent isotypic sectors has vanishing diagonal blocks in Eq.~\eqref{eq:block-formula}; the general statement is the definition of the commutant component.
\end{proof}

\begin{proposition}[Creating a link while transporting a charge]
\label{prop:charged}
Let $r:K\to U(V_r)$ be a finite-dimensional continuous unitary representation, and let an oriented edge point from $i$ to $j$. Work between the following two occupation sectors. In the input a single mobile charge lies at $j$, the site $i$ is empty, and the edge is inactive. In the output the sites have exchanged occupations and the edge is active. Local matter vacua are singlets. Identify these spaces with $V_r$ and $L^2(K;V_r)$, respectively. Every bounded intertwiner for the two independent endpoint groups between these sectors has the form
\begin{equation}
 (W_C v)(U)=r(U)Cv,\qquad C\in \operatorname{End}_K(V_r).
 \label{eq:charged-transport}
\end{equation}
Moreover $W_C^\dagger W_C=C^\dagger C$. In particular, for irreducible $r$ the isometric channel is unique up to phase. The neutral case is the trivial representation. On the original matter--link Hilbert space the map can be extended by zero on the other input sectors.
\end{proposition}

\begin{proof}
On the input, $(g,h)\in K_i\times K_j$ acts by $r(h)$; on the output it acts as $f(U)\mapsto r(g)f(g^{-1}Uh)$. In finite dimension any map between these sectors is given by a matrix of $L^2$ functions $F(U)$, with $(Wv)(U)=F(U)v$. Taking $h=1$ in the intertwining identity makes $U\mapsto r(U)^\dagger F(U)$ fixed by every left translation as an $L^2$ matrix. Haar projection onto constants gives $r(U)^\dagger F(U)=C$ almost everywhere. The remaining endpoint action requires $C r(h)=r(h) C$. Conversely these conditions give an intertwiner, and pointwise unitarity and normalized Haar measure give the stated isometry criterion. For irreducible $r$ apply Schur's lemma. The commutant formula is the concrete realization of compact Frobenius reciprocity for the diagonal subgroup of $K\times K$.
\end{proof}

\section{A globally defined graph-changing Hamiltonian}
\label{sec:hamiltonian}

Let $\widehat n_e$ project onto the active sector of edge $e$ and let $\bm E_e^2$ be the quadratic Casimir of (say) the left regular action on $L^2(K)$, i.e.\ minus the Laplace--Beltrami operator of a bi-invariant metric.  All sums below run over the \emph{fixed} ambient catalogs of Assumption~\ref{ass:ambient}; no term depends on the graph state.  Matter hopping and plaquette terms are conditioned on activation by occupation projectors:
\begin{align}
 H_{\rm hop}&=-t\sum_{e=(i,j)\in E_{\rm pot}}\widehat n_e
 \left(\psi_i^\dagger r(U_e)\psi_j+{\rm h.c.}\right),\nonumber\\
 H_E&=\frac{g^2}{2}\sum_{e\in E_{\rm pot}}
 \widehat n_e\,\bm E_e^2,\nonumber\\
 H_B&=-\frac1{g^2}\sum_{p\in\mathcal P_{\rm pot}}J_p
 \Bigl(\prod_{e\in p}\widehat n_e\Bigr)
 \operatorname{Re}\tr_r U_p.
 \label{eq:gauge-H}
\end{align}
For the seed catalog $\{T_s\}$ the total Hamiltonian is
\begin{align}
 H_{\rm tot}={}&H_{\rm graph}+H_E+H_B+H_{\rm hop}
 +H_{\rm mass}+H_{\rm int}\nonumber\\
 &-\sum_s\Gamma_s\left[\Ecal_{Z_s}(T_s)+\Ecal_{Z_s}(T_s)^\dagger\right],
 \label{eq:total-H}
\end{align}
where $H_{\rm graph}$ is any bounded self-adjoint function of the occupations $\{\widehat n_e\}$ and of gauge-invariant link spectra---assumed, wherever locality is invoked, to be presented as a sum of uniformly bounded terms of ambient diameter at most $\max(1,R,\ell_{\max})$---and $H_{\rm mass},H_{\rm int}$ are bounded self-adjoint on-site matter terms invariant under the on-site gauge action. The couplings multiplying Hermitian terms are real.  When a plaquette in $\mathcal P_{\rm pot}$ is only partially active, its occupation projector annihilates the term: partially active cycles contribute zero, not an ill-defined holonomy.

\begin{theorem}[Self-adjointness on the electric domain]
\label{thm:self-adjoint}
Under Assumption~\ref{ass:ambient} with $K$ a compact Lie group, let $D_0\subset\Hh$ be the algebraic span of vectors that are finite tensor products of matter states, inactive states $|0\rangle_e$, and Peter--Weyl matrix-element states on active links.  Then:
\begin{enumerate}[label=(\roman*)]
\item $H_E$ is essentially self-adjoint on $D_0$ and nonnegative;
\item every other term in Eq.~\eqref{eq:total-H} is a bounded self-adjoint operator;
\item $H_{\rm tot}$ is self-adjoint on $D(H_E)$ and essentially self-adjoint on $D_0$;
\item every gauge unitary $\mathcal U(\bm g)$ maps $D_0$ into $D_0$ and $D(H_E)$ onto $D(H_E)$.
\end{enumerate}
\end{theorem}

\begin{proof}
(i) By Peter--Weyl, $L^2(K)=\bigoplus_\pi V_\pi\otimes V_\pi^*$ and the Casimir acts in the $\pi$ block as the scalar $c_\pi\ge0$; on the direct sum with the inactive line, $\widehat n_e\bm E_e^2$ is a nonnegative diagonal operator with a total orthonormal eigenbasis, hence essentially self-adjoint on the span of that basis.  The edge terms commute and act on disjoint tensor factors, so their sum is essentially self-adjoint on $D_0$ and nonnegative.  (ii) Occupation projectors have norm one; $\operatorname{Re}\tr_rU_p$ is multiplication by a continuous function bounded by $\dim r$; hopping is bounded because matter is finite dimensional per site, fermionic mode operators are bounded, and matrix elements of a unitary representation are bounded by one (Lemma~\ref{lem:convention}); the moves are bounded by Theorem~\ref{thm:conditional-expectation}; $H_{\rm graph},H_{\rm mass},H_{\rm int}$ are bounded by hypothesis.  (iii) A bounded symmetric perturbation of a self-adjoint operator is self-adjoint on the same domain and essentially self-adjoint on any core (Kato--Rellich) \cite{reedsimon1975,kato1966}.  (iv) Gauge unitaries permute Peter--Weyl matrix elements within isotypic blocks, fix $|0\rangle_e$, act unitarily on finite-dimensional matter factors, and commute with the Casimirs; hence they preserve $D_0$ and, commuting with $H_E$ on the diagonal eigenbasis, map $D(H_E)$ onto itself.
\end{proof}

\begin{theorem}[Exact Gauss invariance as self-adjoint operators]
\label{thm:Gauss}
For every $\bm g$, $\mathcal U(\bm g)H_{\rm tot}\mathcal U(\bm g)^\dagger=H_{\rm tot}$ as an equality of self-adjoint operators (domains included).  Consequently $\mathcal U(\bm g)$ commutes with every bounded function of $H_{\rm tot}$, in particular with $e^{-itH_{\rm tot}}$, and the physical subspace $\Hh_\phys=\{\psi:\mathcal U(\bm g)\psi=\psi\;\forall\bm g\}$ is invariant under the dynamics while the graph changes.  Equivalently, the spectral measure of $H_{\rm tot}$ commutes with the full gauge-group representation. Invariance is formulated throughout in terms of the finite gauge unitaries and the spectral measure, so no commutator identity involving unbounded infinitesimal Gauss generators is required.
\end{theorem}

\begin{proof}
Occupations and electric Casimirs are invariant; plaquette and hopping terms are invariant by Lemma~\ref{lem:convention}; the on-site matter terms are invariant by assumption; the projected moves lie in the commutant by Theorem~\ref{thm:conditional-expectation}; $H_{\rm graph}$ is invariant by hypothesis.  Thus conjugation fixes $H_{\rm tot}$ on the core $D_0$, and by Theorem~\ref{thm:self-adjoint}(iv) it also fixes the domain; equality of essentially self-adjoint operators on a common invariant core extends to their closures and hence to all bounded functional calculus.
\end{proof}

On a fixed occupation sector with the moves switched off, for occupation-preserving graph and matter terms, Eq.~\eqref{eq:total-H} contains the standard electric, plaquette and matter-hopping terms of Hamiltonian lattice gauge theory on the active graph, together with the specified extra graph and matter terms.  The graph-changing construction therefore embeds Kogut--Susskind theory in a larger exactly constrained Hilbert space rather than modifying it.

\section{Locality of graph-changing dynamics}
\label{sec:locality}

Locality statements require a metric.  We use the shortest-path metric of the given ambient graph.  The results below show that this is not a technical preference: the ambient cone exists, whereas no uniform configurationwise bound can be controlled solely by the pre-move active-graph distance.

\begin{theorem}[Ambient Lieb--Robinson cone]
\label{thm:ambient-LR}
Take bounded local observables $A,B$ supported on $X,Y$, respectively (parity even in the fermionic case). Consider one ambient complex or a family satisfying the uniform bounds stated after Assumption~\ref{ass:ambient}. Write $H_{\rm tot}=H_E+\Phi$, where $\Phi=\sum_Z\Phi(Z)$ collects the bounded terms, each of ambient diameter at most $R'=\max(1,R,\ell_{\max})$. Associate each edge tensor factor with its endpoints and use the resulting incidence extension of $d_\amb$ for supports. Assume that, for some $\mu>0$,
\begin{equation}
 \|\Phi\|_\mu=\sup_x\sum_{Z\ni x}|Z|e^{\mu\operatorname{diam}(Z)}\|\Phi(Z)\|<\infty
 \label{eq:LR-norm}
\end{equation}
uniformly in the family. Then constants $C_\mu,v_\mu<\infty$, depending only on the uniform ambient and interaction bounds, satisfy
\begin{align}
 &\bigl\|[e^{itH_{\rm tot}}Ae^{-itH_{\rm tot}},B]\bigr\|\nonumber\\
 &\quad\le C_\mu\|A\|\|B\|
 \sum_{x\in X}\sum_{y\in Y}
 e^{-\mu[d_\amb(x,y)-v_\mu|t|]}.
 \label{eq:LR}
\end{align}
The constants are independent of $N$ only for a family obeying these uniform hypotheses. Termwise gauge projection does not increase $\|\Phi\|_\mu$.
\end{theorem}

\begin{proof}
$H_E$ is a sum of commuting per-edge terms, so conjugation by $e^{itH_E}$ preserves every support and operator norm. The interaction picture is therefore generated by a time-dependent bounded interaction with the same norm~\eqref{eq:LR-norm}. The standard finite-range Lieb--Robinson iteration on a bounded-degree metric graph gives Eq.~\eqref{eq:LR}, including the displayed support sum \cite{liebrobinson1972,nachtergaele2010}; for even CAR interactions and observables the same commutator iteration applies \cite{nachtergaele2017CAR}. the interaction-picture treatment of unbounded on-site or on-edge terms is classical \cite{nachtergaele2009}. Undoing the conjugation preserves supports.
\end{proof}

\begin{proposition}[No uniform configurationwise active-metric cone]
\label{prop:no-active-cone}
Let $P_G$ be the projector onto an occupation configuration $G$.  No estimate of the form
\begin{align}
 &\bigl\|[e^{itH}A_xe^{-itH},B_y]P_G\bigr\|\nonumber\\
 &\qquad\le \|A\|\|B\|F\!\left(d_G(x,y)\right)g(t),
 \qquad F(d)\xrightarrow{d\to\infty}0,
 \label{eq:no-cone}
\end{align}
can hold uniformly, even with $P_G$ replaced by $P_G P_{\phys}$, where $P_{\phys}$ is the orthogonal projection onto the Gauss-invariant subspace. In fact, for arbitrarily long active paths of length $n$ there are norm-one, gauge-invariant endpoint observables for which
\begin{equation}
 \bigl\|[e^{itH}Z_x e^{-itH},Z_y]P_{G_n}P_{\phys}\bigr\|
 \ \ge\ 2|\sin(2\Gamma t)| .
 \label{eq:first-order}
\end{equation}
Here $\Gamma$ is a fixed real coupling. The ambient degree is at most two, and $d_{G_n}(x,y)=n$.
\end{proposition}

\begin{proof}
Take the path of length $n\ge2$ from $x$ to $y$ with an additional potential edge $e=(x,y)$. Choose a finite group and a nontrivial irreducible charge $r$; $G_n$ has the path active and $e$ inactive. Give both endpoints a singlet vacuum and a mobile one-particle sector $V_r$, and place a static conjugate charge $\overline V_r$ at $y$. In a normalized input vector $u$ the mobile charge at $y$ and the spectator form their invariant unit singlet, the site $x$ is empty, and all active path links carry the constant Haar wavefunction. Thus $P_{G_n}P_{\phys}u=u$. Take $W=W_I$ from Proposition~\ref{prop:charged}, tensored with the identity on the spectator and the path; let $H=\Gamma(W+W^\dagger)$, choosing the other interactions, including the optional finite-group electric operator, zero. This is a parity-even, gauge-invariant move of ambient range one. The vector $v=Wu$ is physical, normalized and orthogonal to $u$. On $\mathrm{span}\{u,v\}$, $H=\Gamma\sigma_x$. For $Z_z=1-2n_z$ with $n_z$ the mobile occupation, one has $Z_x=\sigma_z$ and $Z_y=-\sigma_z$ in this ordered basis. The commutator in~\eqref{eq:first-order}, applied to $u$, has norm $2|\sin(2\Gamma t)|$ by the Pauli rotation formula. At any fixed $t$ for which this is nonzero the lower bound is independent of $n$. It contradicts~\eqref{eq:no-cone} for finite $g(t)$ as $n\to\infty$.
\end{proof}

Dynamical links and changing causal geometry already occur in quantum graph models \cite{hamma2010}. Here the new restriction is that the shortcut and charge transport act within the Gauss-law sector, with an explicit commutator lower bound. A shortcut-creating move is a bounded local operator \emph{in the ambient geometry} but may connect vertices that are arbitrarily distant in the pre-move active graph.  Proposition~\ref{prop:no-active-cone} therefore excludes a uniform configurationwise cone based only on that distance; it does not exclude every possible state-dependent notion of emergent causality.

\section{Matter-induced graph forces}
\label{sec:forces}

\subsection{Heavy fermions and closed walks}

Let $A_U$ be a Hermitian finite-range block adjacency on the active graph, with each off-diagonal block a fixed scalar edge weight times $r(U_e)$ and the reversed block its adjoint. Set $D_G=mI-tA_U$ with $m>|t|\|A_U\|$; the matrix is then positive definite. More general spin/projector factors obey the same logarithmic expansion but weight each walk by the trace of its full ordered internal-matrix product, not by holonomy alone.

\begin{theorem}[Convergent Wilson-walk expansion]
\label{thm:fermion-expansion}
With $x=t/m$ and one-particle dimension $D$,
\begin{equation}
 \Gamma_F=-\log\det(mI-tA_U)
 =-D\log m+\sum_{\ell=1}^\infty\frac{x^\ell}{\ell}\Tr A_U^\ell.
 \label{eq:fermion-expansion}
\end{equation}
The order-$L$ remainder obeys
\begin{equation}
 \left|\Gamma_F-\Gamma_F^{(\le L)}\right|
 \le\frac{D}{L+1}\frac{(|x|\|A_U\|)^{L+1}}{1-|x|\|A_U\|}.
 \label{eq:fermion-remainder}
\end{equation}
Each trace is a sum over closed length-$\ell$ walks weighted by the trace of their ordered gauge holonomy.
\end{theorem}

\begin{proof}
Factor $D_G=m(I-xA_U)$ and use the norm-convergent logarithm series.  Bounding each eigenvalue tail by the same geometric series gives Eq.~\eqref{eq:fermion-remainder}.  Matrix multiplication expands $\Tr A_U^\ell$ into closed index sequences.
\end{proof}

The length-two terms renormalize local edge and mass contributions, while the first nonbacktracking cycles generate Wilson-loop dependence.  This expansion is controlled only in the heavy or small-hopping regime; it is not a universal low-energy approximation.

\subsection{Scalar determinants, effective resistance, and submodularity}

For a real scalar on a weighted graph, let
\begin{align}
 A_m(w)&=m^2I+L(w)=m^2I+\sum_e w_e b_eb_e^{\mathsf T},\nonumber\\
 \Gamma_B(w)&=\frac12\log\det A_m(w),
 \label{eq:scalar-action}
\end{align}
where $m>0$ and $b_e$ is an oriented incidence vector.  The identities in this subsection are a toolbox assembled from essentially classical ingredients---the matrix determinant lemma, effective-resistance calculus \cite{ghosh2008}, and the log-submodularity of tree connectivity established in the network-design literature \cite{khosoussi2016}---restated in the massive normalization used by the graph free energy.  We record them with proofs because later sections cite their exact constants; no novelty is claimed for them individually.

\begin{theorem}[Exact edge gain and diminishing returns]
\label{thm:scalar-submodular}
For a candidate edge $e$ of conductance $w_e$ added to a set $S$,
\begin{equation}
 \Gamma_B(S\cup\{e\})-\Gamma_B(S)
 =\frac12\log\left[1+w_eR_m^S(e)\right],
 \label{eq:exact-edge-gain}
\end{equation}
where
\begin{equation}
 R_m^S(e)=b_e^{\mathsf T}(m^2I+L_S)^{-1}b_e
 \label{eq:massive-resistance}
\end{equation}
is the massive effective resistance.  Moreover,
\begin{align}
 \frac{\partial\Gamma_B}{\partial w_e}
 &=\frac12b_e^{\mathsf T}A_m^{-1}b_e,\nonumber\\
 \frac{\partial^2\Gamma_B}{\partial w_e\partial w_f}
 &=-\frac12\left(b_e^{\mathsf T}A_m^{-1}b_f\right)^2.
 \label{eq:Hessian}
\end{align}
The full Hessian is negative semidefinite.  Hence $\Gamma_B$ is jointly concave in conductances and the discrete edge functional is monotone submodular.
\end{theorem}

\begin{proof}
Equation~\eqref{eq:exact-edge-gain} is the matrix determinant lemma.  Differentiating $A_m^{-1}$ gives Eq.~\eqref{eq:Hessian}.  If $C_{ef}=b_e^{\mathsf T}A_m^{-1}b_f$, then $C\succeq0$ and the Hessian is $-\tfrac12(C\circ C)\preceq0$ by the Schur product theorem.  If $S\subseteq T$, then $A_T^{-1}\preceq A_S^{-1}$, so the marginal in Eq.~\eqref{eq:exact-edge-gain} decreases.
\end{proof}

The sign with which $\Gamma_B$ enters a graph free energy determines whether the scalar suppresses or favors an edge.  The theorem determines the geometry dependence, not that thermodynamic sign.

\begin{figure*}[!t]
\centering
\begin{minipage}[t]{0.47\textwidth}
\centering
\includegraphics[width=\linewidth]{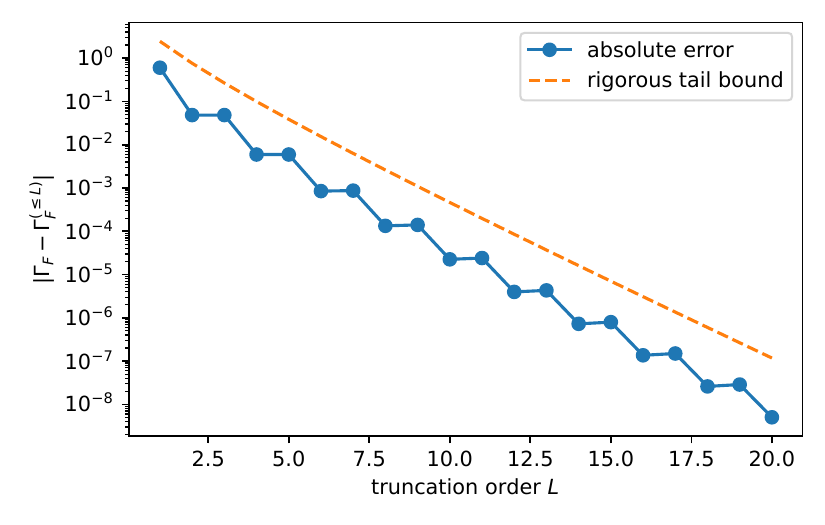}\\[-1mm]
\small (a) Heavy-fermion Wilson-walk convergence.
\end{minipage}\hfill
\begin{minipage}[t]{0.47\textwidth}
\centering
\includegraphics[width=\linewidth]{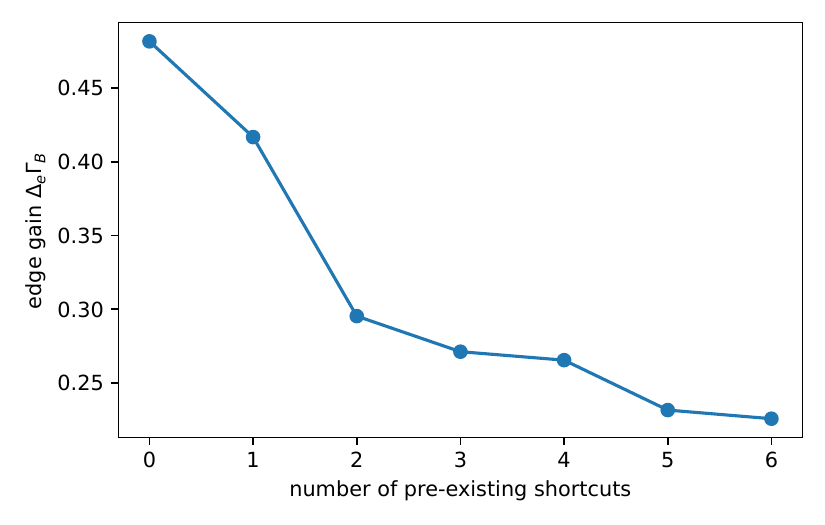}\\[-1mm]
\small (b) Scalar-determinant diminishing returns.
\end{minipage}
\caption{Deterministic illustrations of matter-induced graph forces.  (a) On a gauge-decorated 3-regular circulant graph with 12 vertices, the exact heavy-fermion truncation error remains below the rigorous spectral-norm tail bound of Theorem~\ref{thm:fermion-expansion}.  (b) The exact gain for adding a fixed scalar edge decreases as alternative shortcuts are installed, as required by Theorem~\ref{thm:scalar-submodular}.}
\label{fig:matter-feedback}
\end{figure*}

\begin{theorem}[Massless spanning-tree limit]
\label{thm:tree-limit}
Let $G$ be a connected weighted graph on $N$ vertices with weighted spanning-tree enumerator $\tau(G)$.  Then
\begin{equation}
 \Gamma_B(m;G)=\log m+\frac12\log[N\tau(G)]+o(1)
 \qquad(m\downarrow0).
 \label{eq:massless-limit}
\end{equation}
If an edge $e$ of weight $w$ is added, then
\begin{align}
 \frac{\tau(G+e)}{\tau(G)}&=1+wR_{\rm eff}^G(e),\nonumber\\
 \Delta_e\Gamma_B&\longrightarrow\frac12\log[1+wR_{\rm eff}^G(e)].
 \label{eq:tree-update}
\end{align}
Consequently, maximizing the massless determinant over at most $k$ candidate edges is a monotone-submodular maximization problem; the greedy algorithm achieves the standard $1-1/e$ guarantee for the normalized logarithmic objective \cite{khosoussi2016}.
\end{theorem}

\begin{proof}
By the matrix-tree theorem, the nonzero Laplacian eigenvalues obey $\prod_{j=2}^N\lambda_j=N\tau(G)$, which gives Eq.~\eqref{eq:massless-limit}.  Applying the determinant lemma to a reduced Laplacian gives the edge-update identity and the equivalent tree--effective-resistance ratio.  The last claim is the standard greedy guarantee for monotone submodular maximization under a cardinality constraint.
\end{proof}

\subsection{A finite-species entropy obstruction}

The determinant forces above are extensive on bounded-degree graphs; the following lemma proves this rather than assuming it.

\begin{lemma}[Extensive determinant window]
\label{lem:extensive}
Let $G$ range over graphs on $N$ vertices with maximal degree $q$ and edge weights in $(0,w_{\max}]$.  Then for a massive scalar,
\begin{equation}
 N\log m\;\le\;\Gamma_B(m;G)\;\le\;\frac N2\log\bigl(m^2+2qw_{\max}\bigr),
 \label{eq:scalar-window}
\end{equation}
and for a fermion species whose one-particle operator $D_G$ (of dimension $D_1=O(N)$) has all singular values in a fixed window $[\delta,\Lambda]$ with $0<\delta\le\Lambda$,
\begin{equation}
 D_1\log\delta\;\le\;\log|\det D_G|\;\le\;D_1\log\Lambda.
 \label{eq:fermion-window}
\end{equation}
Hence any effective energy generated by a fixed finite number of such species, with uniform one-particle dimension per vertex and fixed couplings, has oscillation at most $CN$ over the ensemble, with $C$ depending only on $(m,q,w_{\max},\delta,\Lambda)$ and the number of species.
\end{lemma}

\begin{proof}
Every Laplacian eigenvalue lies in $[0,2qw_{\max}]$ by Gershgorin's theorem, so each of the $N$ logarithms in $\Gamma_B$ lies in $[\log m,\tfrac12\log(m^2+2qw_{\max})]$, giving Eq.~\eqref{eq:scalar-window}.  Equation~\eqref{eq:fermion-window} is immediate from the singular-value window.  Summing finitely many windows gives the oscillation bound.
\end{proof}

\begin{theorem}[Finite-species entropy barrier]
\label{thm:entropy-barrier}
Fix degree $q\ge3$ and let $N\to\infty$ through integers for which $qN$ is even.  Let $\Omega_N$ be the set of labeled simple $q$-regular graphs on $N$ vertices.  Let $E_N(G)$ be a real, isomorphism-invariant effective energy generated by a fixed finite number of massive Gaussian fields or by a fermionic prescription whose real contribution obeys the determinant-modulus window of Lemma~\ref{lem:extensive} (for example paired species or an explicitly phase-quenched weight), so that
\begin{equation}
 \max_{G\in\Omega_N}E_N(G)-\min_{G\in\Omega_N}E_N(G)\le CN.
 \label{eq:energy-oscillation}
\end{equation}
Then for any family $\mathcal A_N\subset\Omega_N$ with $\log|\mathcal A_N|=O(N)$, the Gibbs probability at fixed inverse temperature $\beta<\infty$ satisfies
\begin{equation}
 \mathbb P_{N,\beta}(\mathcal A_N)
 \le \exp[O(N)]\frac{|\mathcal A_N|}{|\Omega_N|}\longrightarrow0,
 \label{eq:entropy-probability}
\end{equation}
because $\log|\Omega_N|=(q/2)N\log N+O(N)$ \cite{bender1978,mckay1991,wormald1999}.  Thus finitely many uniformly gapped species with fixed couplings cannot by themselves concentrate the finite-temperature measure on a family of only $\exp[O(N)]$ graphs inside the $\exp[\Theta(N\log N)]$ regular-graph ensemble.
\end{theorem}

\begin{proof}
The Gibbs numerator of $\mathcal A_N$ is at most $|\mathcal A_N|e^{-\beta E_{\min}}$, while the partition function is at least $|\Omega_N|e^{-\beta(E_{\min}+CN)}$ by Eq.~\eqref{eq:energy-oscillation}.  Standard fixed-degree enumeration gives the stated asymptotics for $|\Omega_N|$.
\end{proof}

\begin{corollary}[Unlabeled ensembles]
\label{cor:unlabeled}
Fix $q\ge3$ and the same admissible sequence of $N$.  Let $\widetilde\Omega_N$ be the set of isomorphism classes of simple $q$-regular graphs on $N$ vertices, and define the Gibbs measure on $\widetilde\Omega_N$ at inverse temperature $\beta<\infty$ by the same isomorphism-invariant energy.  Then for any family $\widetilde{\mathcal A}_N\subseteq\widetilde\Omega_N$ with $\log|\widetilde{\mathcal A}_N|=O(N)$,
\begin{equation}
 \widetilde{\mathbb P}_{N,\beta}(\widetilde{\mathcal A}_N)
 \le\exp[O(N)]\frac{|\widetilde{\mathcal A}_N|}{|\widetilde\Omega_N|}\longrightarrow0 .
 \label{eq:unlabeled-probability}
\end{equation}
\end{corollary}

\begin{proof}
Every $S_N$ orbit of labeled graphs has size at most $N!$, so $|\widetilde\Omega_N|\ge|\Omega_N|/N!$ and $\log|\widetilde\Omega_N|\ge(q/2-1)N\log N+O(N)$, which is superextensive for $q\ge3$.  The oscillation bound~\eqref{eq:energy-oscillation} descends to isomorphism classes because $E_N$ is isomorphism invariant, and the numerator--denominator estimate of Theorem~\ref{thm:entropy-barrier} applies verbatim.
\end{proof}

\begin{remark}
\label{rem:entropy-scope}
(i) The unlabeled ensemble of Corollary~\ref{cor:unlabeled} is a distinct ensemble, not an automatic quotient of the labeled Gibbs measure; the trivial orbit bound $|\widetilde\Omega_N|\ge|\Omega_N|/N!$ already makes its entropy superextensive for $q\ge3$.  (ii) The theorem does not prevent matter from changing the zero-temperature ground-state ordering, lifting degeneracies inside an already restricted sector, or contributing when the number or coupling of species scales with $N$; finite-temperature concentration over the full regular-graph ensemble therefore requires superextensive discrimination, matter content growing with $N$, or a zero-temperature limit taken before the thermodynamic one.  (iii) For fermions, Eq.~\eqref{eq:fermion-window} constrains $|\det D_G|$; no positivity of the determinant is assumed.
\end{remark}

\section{Gap-protected overlap fermions}
\label{sec:overlap}

A bare graph has no canonical chirality matrix, Clifford action, or spin structure.  The inputs are therefore stated as explicit data.

\begin{assumption}[Wilson--Dirac data]
\label{ass:wilson-data}
A subfamily $\mathcal G_{\rm cell}$ of edge-occupation configurations carries an oriented cell structure and a fixed ambient spinor space $\mathcal S=\bigoplus_{x\in V}S_x$ with site-diagonal Hermitian chirality matrix $\gamma_5$, $\gamma_5^2=1$, and $\Tr_{\mathcal S}\gamma_5=0$. For each $G\in\mathcal G_{\rm cell}$ and gauge configuration $U$, a gauge-covariant, $\gamma_5$-Hermitian Wilson--Dirac operator $D_W(G,U)$ acts on all of $\mathcal S$ and has ambient range $r_0$. Its Hermitian kernel
\begin{equation}
 H_W(G,U)=\gamma_5[D_W(G,U)-m_0]
\end{equation}
satisfies $\|H_W(G,U)\|\le\Lambda$. Writing $S(\bm g)$ for the spinor gauge representation, set $V(\bm g)=S(\bm g)^\dagger$ for the passive transformation of coefficients. Thus $V(\bm g\bm h)=V(\bm h)V(\bm g)$, as required by $(U^{\bm g})^{\bm h}=U^{\bm g\bm h}$. It commutes with $\gamma_5$ and obeys $H_W(G,U^{\bm g})=V(\bm g)H_W(G,U)V(\bm g)^\dagger$, where $U_{ij}^{\bm g}=g_i^{-1}U_{ij}g_j$. A physical chiral interpretation requires an even-dimensional cell complex; the one-dimensional ring in the verification suite is only an algebraic regression test of the finite-matrix identities.
\end{assumption}

Given these data, define
\begin{equation}
 \epsilon=\sgn H_W,\qquad
 D_{\ov}=\frac1a(1+\gamma_5\epsilon).
 \label{eq:overlap-definition}
\end{equation}
The overlap construction originates with Neuberger \cite{neuberger1998}; overlap fermions on general graphs have been considered in Ref.~\cite{matsuura2025}.  The results below concern uniformity and stability under graph dynamics.

\subsection{Exact algebra and gauge covariance}

\begin{theorem}[Finite-graph Ginsparg--Wilson relation]
\label{thm:GW}
If $H_W$ is invertible and Hermitian, then $\epsilon^2=1$ and
\begin{equation}
 \gamma_5D_{\ov}+D_{\ov}\gamma_5=aD_{\ov}\gamma_5D_{\ov}.
 \label{eq:GW}
\end{equation}
Define the finite-dimensional overlap chiral index by
\begin{equation}
 I(H_W)\equiv\Tr\!\left[\gamma_5\left(1-\frac a2D_{\ov}\right)\right]
 =-\frac12\Tr\epsilon.
 \label{eq:index}
\end{equation}
This is the chiral zero-mode/trace invariant, not the ordinary Fredholm index of a square finite matrix. Under the covariance assumptions above, $D_{\ov}$ transforms by conjugation and its spectrum and $I(H_W)$ are gauge invariant.
\end{theorem}

\begin{proof}
Substitution of Eq.~\eqref{eq:overlap-definition} and $\epsilon^2=1$ gives Eq.~\eqref{eq:GW}. The trace identity follows from $\Tr\gamma_5=0$. Gauge covariance uses the spectral functional calculus and $[V(\bm g),\gamma_5]=0$.
\end{proof}

\subsection{Locality from a uniform gap}

The next theorem is a configuration-uniform application of established sparse matrix-function decay and fixed-lattice overlap locality \cite{benzi2007,hernandez1999}; the content here is that the constants are uniform over every configuration in $\mathcal G_{\rm cell}$ with the same gap ratio and range, which is exactly the form needed for the compatibility theorem of Sec.~\ref{sec:stability}.

\begin{theorem}[Uniform graph-distance locality]
\label{thm:overlap-locality}
Assume $H_W$ has ambient range $r_0$, $\|H_W\|\le\Lambda$, and
\begin{equation}
 \spec(H_W^2)\subset[\delta^2,\Lambda^2],\qquad\delta>0.
 \label{eq:Wilson-gap}
\end{equation}
If \(r_0=0\), the sign is site diagonal. For \(r_0>0\), if \(\Lambda=\delta\), then \(\sgn H_W=H_W/\delta\) already has range \(r_0\). Otherwise set $\rho=(\Lambda+\delta)/(\Lambda-\delta)$.  For every $1<\widehat\rho<\rho$, there is a constant $C_{\widehat\rho}$, depending only on $\widehat\rho$ and $\delta/\Lambda$ and not on the graph or its size, such that
\begin{equation}
 \|(D_{\ov})_{xy}\|
 \le\frac{C_{\widehat\rho}}a\,
 \widehat\rho^{-\max\{0,\lfloor d_\amb(x,y)/(2r_0)\rfloor-1\}}.
 \label{eq:overlap-decay}
\end{equation}
Thus the overlap localization length is uniformly bounded whenever the gap ratio $\delta/\Lambda$ and $r_0$ are uniform over the family.
\end{theorem}

\begin{proof}
For \(r_0=0\), apply the sign separately to each site block. When \(\Lambda=\delta\), the exact relation is immediate. Otherwise map \([\delta^2,\Lambda^2]\) affinely to $[-1,1]$.  The function $z\mapsto z^{-1/2}$ is analytic on the corresponding Bernstein ellipse with limiting parameter $\rho$, so for every $1<\widehat\rho<\rho$ there are degree-$k$ polynomials $p_k$ with $\sup_{[\delta^2,\Lambda^2]}|z^{-1/2}-p_k(z)|\le C_{\widehat\rho}'\widehat\rho^{-k}$ \cite{trefethen2013}.  The operator $H_Wp_k(H_W^2)$ has ambient range at most $(2k+1)r_0$ and approximates $\sgn H_W=H_W(H_W^2)^{-1/2}$ in norm.  For \(d_\amb(x,y)\le r_0\) use \(\|\sgn H_W\|=1\). Otherwise choose the largest \(k\) with $(2k+1)r_0<d_\amb(x,y)$; then the block of $H_Wp_k(H_W^2)$ vanishes at $(x,y)$ and the error bound gives Eq.~\eqref{eq:overlap-decay}.
\end{proof}

\begin{figure*}[!t]
\centering
\includegraphics[width=0.55\textwidth]{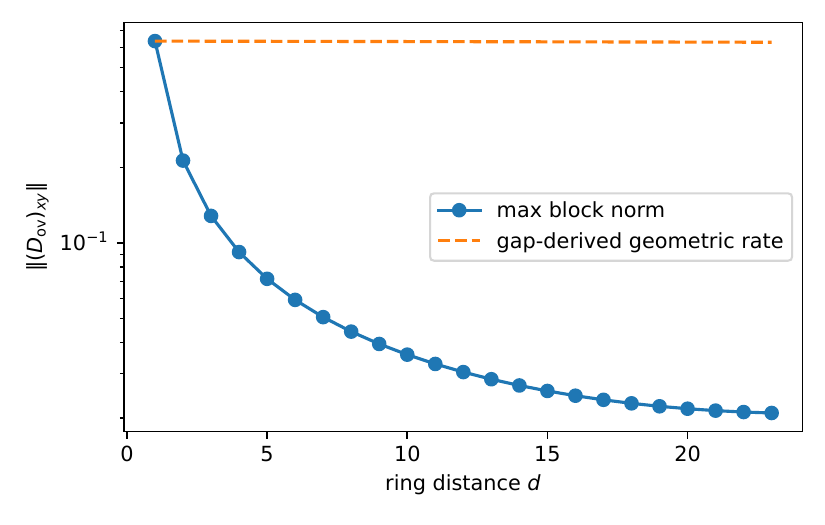}
\caption{Observed block decay of a one-dimensional $U(1)$ Wilson--overlap test operator on a 48-site ring with moderate flux disorder.  The dashed line displays the geometric rate derived from the measured gap; it is a diagnostic normalization, while Theorem~\ref{thm:overlap-locality} supplies the rigorous existence of a graph-size-independent prefactor.}
\label{fig:overlap-decay}
\end{figure*}

\subsection{Chiral-index comparison on the common ambient space}

Because the vertex set and ambient spinor space are fixed, edge moves do not change the dimension of the Wilson kernel; no inactive-site stabilization is required.

\begin{theorem}[Gap and rank control]
\label{thm:index-stability}
Let $s\mapsto H_W(s)$ be a norm-continuous family of Hermitian kernels on $\mathcal S$. If an open gap about zero persists, then $I(H_W(s))$ is constant. For two invertible kernels $H,H'$,
\begin{equation}
 |I(H')-I(H)|\le\rank(H'-H).
 \label{eq:rank-index}
\end{equation}
If $\Delta H=H'-H=P_S\Delta HP_S$ for a set $S$ of sites, then $\rank\Delta H\le d_s|S|$, where $d_s=\max_x\dim S_x$. If every nonzero matrix element of $\Delta H$ merely has at least one endpoint in $S$, the general bound is $\rank\Delta H\le2d_s|S|$.
\end{theorem}

\begin{proof}
Along a gapped norm-continuous path, the positive and negative spectral projections vary continuously and retain their integer ranks. The min--max principle gives $|n_-(H')-n_-(H)|\le\rank(H'-H)$, and Eq.~\eqref{eq:index} identifies the chiral-index difference with the inertia difference. The support estimates follow by factoring through $P_S$ and by subadditivity of rank.
\end{proof}

\begin{theorem}[Lipschitz stability of the sign and determinant]
\label{thm:Lipschitz}
If Hermitian $H,H'$ have spectra outside $(-\delta,\delta)$, then
\begin{align}
 \|\sgn H-\sgn H'\|&\le\frac{\|H-H'\|}{\delta},\nonumber\\
 \|D_{\ov}(H)-D_{\ov}(H')\|&\le\frac{\|H-H'\|}{a\delta}.
 \label{eq:sign-Lipschitz}
\end{align}
If only $H$ has gap $\delta_H$ and $\varepsilon=\|H-H'\|<\delta_H$, then $H'$ has gap at least $\delta_H-\varepsilon$, the chiral indices agree, and
\begin{equation}
 \|D_{\ov}(H)-D_{\ov}(H')\|
 \le\frac{\varepsilon}{a(\delta_H-\varepsilon)}.
 \label{eq:one-sided}
\end{equation}
Further, if an invertible $n\times n$ matrix $D$ has smallest singular value $\delta$ and $\|E\|<\delta$, then along the continuous logarithm branch
\begin{equation}
 |\log\det(D+E)-\log\det D|
 \le n\log\frac{\delta}{\delta-\|E\|}.
 \label{eq:determinant-bound}
\end{equation}
The bound controls both the determinant modulus and its continuously unwrapped phase.
\end{theorem}

\begin{proof}
For an invertible Hermitian matrix,
$\sgn H=\pi^{-1}\int_{-\infty}^{\infty}H(H^2+s^2)^{-1}\dd s$, and $H(H^2+s^2)^{-1}=\tfrac12[(H-\mathrm{i}s)^{-1}+(H+\mathrm{i}s)^{-1}]$.  The resolvent identity therefore gives
\begin{align*}
\sgn H-\sgn H'={}&-\frac1{2\pi}
\int_{-\infty}^{\infty}\sum_{\pm}
(H\mp\mathrm{i}s)^{-1}\nonumber\\
&\qquad\times(H-H')(H'\mp\mathrm{i}s)^{-1}\,\dd s .
\end{align*}
while a spectral gap $\delta$ implies $\|(H\mp\mathrm{i}s)^{-1}\|\le(\delta^2+s^2)^{-1/2}$; since $\pi^{-1}\int_{-\infty}^{\infty}(\delta^2+s^2)^{-1}\dd s=\delta^{-1}$, Eq.~\eqref{eq:sign-Lipschitz} follows.  For the one-sided statement, Weyl's inequality gives $H'$ the gap $\delta_H-\varepsilon$; running the same integral with the two gaps $\delta_H$ and $\delta_H-\varepsilon$ gives $\|\sgn H-\sgn H'\|\le\varepsilon/(\delta_H-\varepsilon)$, and no eigenvalue of the straight path $H+s(H'-H)$, $s\in[0,1]$, can cross zero, so the chiral indices agree by Theorem~\ref{thm:index-stability}.  Finally, Jacobi's formula and $\|(D+sE)^{-1}\|\le(\delta-s\|E\|)^{-1}$ integrate to Eq.~\eqref{eq:determinant-bound}.
\end{proof}

The Nielsen--Ninomiya obstruction and continuum anomaly conditions remain operative \cite{nielsen1981,ginspargwilson1982,narayanan1995,luscher1998}.  Graph dynamics is not an anomaly-cancellation mechanism.

\section{Compatibility theorem for projected moves}
\label{sec:stability}

The gauge-dynamical and Wilson-kernel statements live on different levels and must not be conflated. A projected seed is an operator on the quantum graph Hilbert space; $H_W(G,U)$ is configurationwise data. Call an occupation-sector transition $G\to G'$ \emph{kernel-admissible} if both configurations lie in $\mathcal G_{\rm cell}$ and
\begin{equation}
 \|H_W(G',U')-H_W(G,U)\|\le\varepsilon
 \label{eq:kernel-admissible}
\end{equation}
for the gauge data compared. This is an explicit hypothesis, not a consequence of the move amplitude $\Gamma$.

\begin{theorem}[Gauge compatibility and conditional kernel stability]
\label{thm:move-stability}
Adopt Assumptions~\ref{ass:ambient} and~\ref{ass:wilson-data}. Let $T$ be a seed with $\|T\|\le1$ supported on a region of ambient diameter at most $R$, and set
\begin{equation}
 H'_{\rm tot}=H_{\rm tot}-\Gamma[\Ecal_Z(T)+\Ecal_Z(T)^\dagger].
 \label{eq:perturbed-H}
\end{equation}
Then:
\begin{enumerate}[label=(\roman*)]
\item $H'_{\rm tot}$ is self-adjoint on $D(H_E)$, commutes with every gauge unitary, and preserves $\Hh_\phys$. Its added term has norm at most $2|\Gamma|$. For the neutral creation/deletion and rewiring catalog, its Hermitian combination is nonzero; for a general seed, nonvanishing must be checked separately.
\item The ambient bound~\eqref{eq:LR} holds with the interaction norm~\eqref{eq:LR-norm} increased by at most the weighted norm of the one added term. Uniformity in $N$ requires the uniform-family hypotheses of Theorem~\ref{thm:ambient-LR}.
\item For any kernel-admissible transition with initial gap $\delta$ and $\varepsilon<\delta$, the final kernel has gap at least $\delta-\varepsilon$, the two overlap operators satisfy Theorem~\ref{thm:overlap-locality} with their respective gap ratios, $\|D'_{\ov}-D_{\ov}\|\le\varepsilon/[a(\delta-\varepsilon)]$, and their chiral indices agree.
\item Without the smallness condition, provided both endpoint kernels are invertible, the generic certificate is $|I(H_W')-I(H_W)|\le\rank(H_W'-H_W)$, with the support refinements of Theorem~\ref{thm:index-stability}.
\end{enumerate}
\end{theorem}

\begin{proof}
The projected perturbation is bounded, self-adjoint after symmetrization, and lies in the gauge commutant, proving (i). Support preservation and contractivity of $\Ecal_Z$, followed by Theorem~\ref{thm:ambient-LR}, prove (ii). Weyl's inequality, Theorems~\ref{thm:overlap-locality} and~\ref{thm:Lipschitz}, and the gapped straight-line path prove (iii). Theorem~\ref{thm:index-stability} proves (iv).
\end{proof}

\begin{remark}
The theorem separates what is derived from the quantum move from what is assumed about Wilson kernels. Constructing an operator-valued Wilson kernel on arbitrary graph superpositions and deriving Eq.~\eqref{eq:kernel-admissible} from a microscopic move are open problems, not hidden conclusions of this paper.
\end{remark}

\subsection{A uniformly gapped finite kernel family}

There is a concrete family for which every configuration has a gap
and the small-change test can be checked directly. Let the ambient
degree be at most \(q\), let \(r\) be a unitary representation of
the link group, and work on two chirality copies of
\(\bigoplus_x V_r\). On the active graph let \(A_U\) denote
the gauge-covariant adjacency with edge blocks \(r(U_{xy})\)
and their adjoints; let \(L_U=D_G-A_U\) with \(D_G\) the
active degree operator. Then
\[
 0\le L_U\le 2qI,\qquad \|A_U\|\le q.
\]
Indeed, \(L_U\) is the sum of positive edge difference forms
\(\|f_x-r(U_{xy})f_y\|^2\), and the degree bounds follow
from the row and column sums of block norms.

With \(\gamma_5=\operatorname{diag}(I,-I)\), choose \(m>0\),
\(w\ge0\), \(b\in\mathbb R\), and set
\begin{align*}
 H_W&=\begin{pmatrix}P&B\\ B&-P\end{pmatrix},
 &D_W&=\gamma_5H_W,\\
 P&=mI+wL_U,& B&=bA_U .
\end{align*}
This is a finite gauge-covariant, \(\gamma_5\)-Hermitian
kernel with a positive Wilson-type edge Laplacian. For real
\(|\lambda|<m\), \(P-\lambda I\) is positive and the
Schur complement of \(H_W-\lambda I\) is
\[
 -P-\lambda I-B(P-\lambda I)^{-1}B<0.
\]
Hence the gap is at least \(m\), without assuming \(A_U\)
commutes with \(L_U\). Also
\(\|H_W\|\le m+2qw+q|b|\), uniformly in the
configuration and the size of the ambient graph. Turning \(b\)
off within this family proves that the index is zero. This
example tests configurationwise locality and stability, not
a nontrivial topological phase.

If one edge is added or deleted, with all other gauge data
unchanged, the edge perturbations satisfy
\(\|\Delta A_U\|=1\) and \(\|\Delta L_U\|=2\).
Consequently \(\|\Delta H_W\|\le |b|+2w\).
For \(|b|+2w<m\) the transition meets the small-change
condition in Theorem~\ref{thm:move-stability}; the operator
inequality is independent of the quantum move amplitude.
The gap estimate also holds for larger coefficients, but this
specific small-change certificate then need not apply.

\section{Continuum limits: necessary conditions and obstructions}
\label{sec:continuum}

We state necessary conditions and obstructions rather than a continuum-limit theorem.  Convergence of a few spectra or correlators alone is insufficient; each condition below addresses a specific failure mode.

\begin{definition}[Admissible geometric sequence]
\label{def:admissible-sequence}
A sequence of active weighted graphs and cell complexes, with identification maps $J_N$ from the discrete Hilbert spaces to a fixed continuum Hilbert space over a compact Riemannian spin or spin$^c$ manifold, is \emph{admissible} if:
\begin{enumerate}[label=(C\arabic*)]
\item scalar and one-form discrete energies satisfy Mosco liminf and recovery conditions along $J_N$;
\item link holonomies and bundle transitions converge on reconstructed charts with uniformly controlled curvature;
\item Wilson kernels satisfy a uniform gap, a first-order core expansion, quadratic square control, and generalized \emph{norm}-resolvent convergence along $J_N$ excluding spectral pollution;
\item recognized two-cells are shape regular and provide a consistent oriented-area quadrature.
\end{enumerate}
\end{definition}

Four obstructions explain why each clause is stated the way it is, and why we claim no theorem.

\emph{(O1) Identification maps are data, not bookkeeping.}  The discrete Hilbert spaces vary with $N$; without explicit $J_N$ (as constructed for lattice Dirac operators in Ref.~\cite{nakamura2023}) statements like ``$D_N\to D$'' are not even well typed.  Any future continuum claim for this framework must fix $J_N$ on the ambient complex first.

\emph{(O2) Strong resolvent convergence is not enough.}  For discrete Dirac operators, strong resolvent convergence can hold while norm-resolvent convergence fails, in which case gaps and indices need not transfer to the limit \cite{schmidt2025}.  This is precisely the failure mode that would silently invalidate any transfer of Theorem~\ref{thm:overlap-locality}'s uniform gap to a continuum operator; hence the norm-resolvent requirement in (C3).

\emph{(O3) Discrete Hodge theory needs shape regularity.}  Convergence of discrete forms and Laplacians requires controlled triangulations \cite{dodziuk1976,christiansen2008}; graph dynamics offers no a priori reason to produce them.  Clause (C4) is a requirement on the selected phase, not a consequence of the model.

\emph{(O4) No selection mechanism is exhibited.}  Nothing in this paper shows that the Hamiltonian of Sec.~\ref{sec:hamiltonian} dynamically selects an admissible sequence; the entropy barrier of Theorem~\ref{thm:entropy-barrier} in fact shows that finitely many gapped species cannot do so on their own at $\beta<\infty$.  Whether a graph energetics term $H_{\rm graph}$ can is an open problem, stated as such in Sec.~\ref{sec:discussion}.

Under Definition~\ref{def:admissible-sequence} one expects the standard consequences---Mosco convergence of Dirichlet forms, functional-calculus convergence of overlap operators on cores, small-holonomy recovery of the Yang--Mills action after coupling renormalization---by the cited general theory; we regard a complete proof, with explicit $J_N$ and rates, as a separate paper-length undertaking and do not claim it here.

\section{Deterministic verification}
\label{sec:verification}

The ancillary program \texttt{anc/verify\_gauge\_matter.py} performs deterministic checks of the exact finite statements. It uses exactly pinned NumPy and Matplotlib versions, constructs all graphs internally, fixes one global seed, writes a detached SHA-256 hash of the exact JSON file bytes, normalizes generated-PDF metadata, and exits nonzero on any failure.  Independent implementations are compared where possible: log-determinants via LU factorization and via eigenvalue sums, and the matrix sign function via spectral decomposition and via Newton iteration.

Beyond regression checks of Theorems~\ref{thm:conditional-expectation}, \ref{thm:fermion-expansion}, \ref{thm:scalar-submodular}, \ref{thm:tree-limit}, \ref{thm:GW}, \ref{thm:overlap-locality}, \ref{thm:index-stability}, and~\ref{thm:Lipschitz}, the suite verifies the non-Abelian hopping convention with random $U(3)$ matrices and verifies the move catalog of Lemma~\ref{lem:catalog} on a two-edge $Z_2$ direct-sum model (exact invariance and nonvanishing of the rewiring move; correct Haar-channel projection of a non-invariant seed), performs an \emph{exhaustive} submodularity test over all subset pairs of a four-edge candidate pool in addition to $10^3$ randomized draws, calibrates the matrix-tree machinery against $\tau(K_4)=16$, checks the massless limit Eq.~\eqref{eq:massless-limit} at $m=10^{-3}$ on the Petersen graph, verifies the entropy window of Lemma~\ref{lem:extensive} on four 3-regular graphs, and confirms the rank-index bound Eq.~\eqref{eq:rank-index} under deliberate low-rank kicks.  The principal residuals are summarized in Table~\ref{tab:checks}.

\begin{table}[t]
\caption{Deterministic verification results (seed 15062026).  Values are spectral or absolute residuals unless noted; package versions are recorded in the ancillary JSON.}
\label{tab:checks}
{\scriptsize
\setlength{\tabcolsep}{3pt}
\begin{ruledtabular}
\begin{tabular}{lc}
Check & Result\\
\hline
Non-Abelian hopping covariance & $1.8\times10^{-15}$\\
Endpoint representation residual & $4.0\times10^{-16}$\\
Maximum $Z_2$ Gauss commutator & $0$\\
Gauge-projection idempotence & $7.4\times10^{-16}$\\
Rewiring-move invariance residual & $1.1\times10^{-16}$\\
Rewiring-move norm (nonvanishing) & $1.000$\\
$S_3$ bi-invariant subspace dimension & $1$\\
Order-20 loop error & $5.0\times10^{-9}$\\
Order-20 rigorous bound & $1.2\times10^{-7}$\\
Exhaustive submodularity margin (max) & $-3.1\times10^{-5}$\\
Largest logdet-Hessian eigenvalue & $-8.3\times10^{-2}$\\
Massless-limit residual ($m=10^{-3}$) & $1.7\times10^{-6}$\\
Ginsparg--Wilson residual & $7.7\times10^{-15}$\\
Overlap gauge-covariance residual & $8.3\times10^{-13}$\\
Matrix-sign implementation agreement & $7.1\times10^{-13}$\\
\end{tabular}
\end{ruledtabular}
}
\end{table}

The charged-transport script in the ancillary directory evaluates the standard two-dimensional representation of $S_3$ on every pair of endpoint transformations. It checks the intertwiner-space dimension by a character sum, the isometry, endpoint covariance, and the physical commutator formula using full input and output matrices. These calculations test representative finite instances and regression identities.  They are not substitutes for the analytic proofs, and none of them touches the continuum questions of Sec.~\ref{sec:continuum}.

\paragraph{Which quantities are constant?}
For invertible Hermitian kernels it is the inertia, hence the chiral index and the sign of their real determinant, that stays constant along a gapped finite-dimensional path. The matrix sign operator itself can rotate under a unitary conjugation. For a separate complex matrix $D$ the continuous phase of $\det D$ need not be constant along an invertible path; Eq.~\eqref{eq:determinant-bound} gives a variation bound, not a topological invariance statement. The Wilson kernel gap alone also does not imply that the massless overlap matrix is invertible.

\section{Discussion}
\label{sec:discussion}

Table~\ref{tab:provenance} states explicitly which ingredients of this paper are classical, which are adaptations, and which are contributions.

\begin{table*}[!t]
\caption{Provenance of the main ingredients.}
\label{tab:provenance}
\centering
\footnotesize
\begin{tabular}{@{}ll@{}}
\hline\hline
Ingredient & Status\\
\hline
Matrix-determinant and resistance identities & classical \cite{ghosh2008}\\
Log-submodularity of tree connectivity & known \cite{khosoussi2016}\\
Spanning-tree asymptotics & classical\\
Ginsparg--Wilson algebra & classical \cite{neuberger1998,luscher1998}\\
Overlap locality on fixed lattices & known \cite{hernandez1999}\\
Conditional expectations & classical \cite{umegaki1954}\\
Neutral and charged link-creation channels & model-specific intertwiner classification\\
Compact-group projection theorem & classical theorem; model application in this work\\
Global graph-changing Hamiltonian, self-adjointness, and operator Gauss law & this work\\
Ambient cone and active-distance obstruction & standard bound; exact physical-sector witness\\
Entropy barrier with proved extensivity premise & this work\\
Common-space chiral-index comparison & finite-matrix consequence\\
Gauge/move compatibility theorem & this work; kernel-stability part conditional\\
\hline\hline
\end{tabular}
\end{table*}

The direct-sum edge Hilbert space resolves the elementary kinematic problem of a gauge link that may not exist, and local symmetry fixes the neutral creation channel uniquely.  The conditional-expectation machinery makes Gauss' law compatible with genuinely graph-changing dynamics---exactly, on the correct infinite-dimensional algebra, and with explicit nonvanishing moves.  Locality survives as an ambient-metric statement; Proposition~\ref{prop:no-active-cone} rules out a uniform configurationwise cone based on the pre-move active distance.  Matter backreaction is quantitative but limited: with its extensivity premise established, the entropy theorem shows that geometric selection requires more than finitely many gapped species.  For chiral matter, the uniform-gap locality theorem and common-space index comparison give configurationwise certificates, while the compatibility theorem states exactly which conclusions follow from a projected move and which require a separate kernel-admissibility hypothesis.

Three open problems are explicit.  First, exhibit an $H_{\rm graph}$ whose ground-state sector is an admissible geometric sequence in the sense of Definition~\ref{def:admissible-sequence}; by Theorem~\ref{thm:entropy-barrier}, fixed-positive-temperature concentration over the full regular-graph ensemble onto a family of only \(\exp[O(N)]\) configurations additionally requires superextensive discrimination.  Second, construct identification maps $J_N$ and prove norm-resolvent convergence for one concrete ambient family, upgrading Sec.~\ref{sec:continuum} from obstructions to a theorem.  Third, determine whether the uniform gap hypothesis of Theorem~\ref{thm:overlap-locality} can itself be made dynamical, i.e.\ proved for the low-energy sector of Eq.~\eqref{eq:total-H} in some parameter regime.

\paragraph*{Computational and language-model assistance.}
Generative-AI tools assisted with manuscript editing, verification scripts, and developing the charged-channel classification and physical-sector counterexample. OpenAI ChatGPT also assisted in developing and numerically checking the gapped finite kernel family in this revision. These checks certify only the
explicitly stated computational tests and do not independently validate
all proofs. The author is responsible for the scientific statements,
references, and conclusions.

\appendix

\section{Topological recoupling compatibility (outlook)}
\label{app:fusion}

This appendix is logically independent of the main theorem chain.  It records the limited kinematic observation that topological edge labels are compatible with dynamical adjacency.

Consider a unitary fusion category $\mathcal C$ on a trivalent active graph: edges carry simple labels and vertices carry allowed fusion channels; an elementary graph recoupling is implemented by the unitary $F$ matrix.

\begin{proposition}[Coherent recoupling]
\label{prop:F-move}
If the $F$ symbols are unitary and satisfy the pentagon and triangle identities with the standard bubble normalization, then on a disk with fixed labeled boundary: (i) every elementary recoupling is unitary; (ii) the map between two parenthesized fusion trees is independent of the recoupling path; and (iii) Levin--Wen vertex and plaquette projectors transported by the same graphical calculus are unitarily intertwined.
\end{proposition}

\begin{proof}
Unitarity gives (i).  Mac Lane coherence, represented by the pentagon and triangle moves, gives (ii) \cite{maclane1971}.  Naturality of fusion, loop insertion, and bubble removal gives $P'=U_FPU_F^\dagger$ for every transported local projector, proving (iii) \cite{levinwen2005}.
\end{proof}

Coupling this sector to the gauge-projected moves of the main text---for example, promoting $W_{e\to f}$ to an $F$-matrix-dressed recoupling---is left open; no claim is made that a particular dynamical graph Hamiltonian realizes a desired topological phase.

\section*{Data and code availability}

The script \texttt{anc/check\_gapped\_family.py} checks the uniform block-kernel construction on 80 matrix pairs. The ancillary directory also contains the deterministic verification program, its pinned dependency specification, machine-readable results and an optional SHA-256 digest generated on rerun, a human-readable report, and build instructions.  All figures except the static architecture schematic are regenerated by the program.  No proprietary data are used.

\bibliography{references}

\end{document}